\documentclass[aps,prd,twoside,twocolumn,superscriptaddress,floatfix]{revtex4-2}
\usepackage{amsmath}
\usepackage{tabularx}
\usepackage{bm}
\usepackage{xcolor}
\usepackage{hyperref}
\usepackage{graphicx}

\usepackage{amssymb}

\usepackage{siunitx}

\usepackage{natbib}
\usepackage{multirow}
\usepackage{xcolor}

\usepackage{cleveref}

\usepackage{simpler-wick}
\newcommand{\mgcamb}{\texttt{MGCAMB}}

\newif\ifreviewmarks
\reviewmarkstrue
\definecolor{authorgreen}{RGB}{0,120,0}

\begin{document}
\title{Testing modified gravity on cosmological scales using 21 cm signals from late Universe}

\author{Boyu Zhang}
\affiliation{Department of Astronomy,
University of Science and Technology of China, Hefei 230026, China}
\affiliation{School of Astronomy and Space Science, University of Science and Technology of China, Hefei 230026, China}

\author{Chang Feng}

\altaffiliation{Corresponding author: changfeng@ustc.edu.cn}
\affiliation{Department of Astronomy,
University of Science and Technology of China, Hefei 230026, China}
\affiliation{School of Astronomy and Space Science, University of Science and Technology of China, Hefei 230026, China}

\author{Filipe B. Abdalla}
\affiliation{Department of Astronomy,
University of Science and Technology of China, Hefei 230026, China}
\affiliation{School of Astronomy and Space Science, University of Science and Technology of China, Hefei 230026, China}

\begin{abstract}
Many experiments have confirmed the predictions of general relativity (GR), but it is still a mystery that if the GR predictions can still hold on cosmological scales. With the intensity mapping (IM) of neutral hydrogen (HI) in the late Universe, we can image the three dimensional matter fluctuations that would contain potential signatures departing from the GR predictions. To interpret these deviations expected from the high-sensitivity IM datasets in the future, we need to develop modified gravity (MG) theories. However, the MG effects are very delicate and degenerate with other effects such as dark energy and neutrinos. In this work, we theoretically derive the multifrequency 21-cm power spectra with the MG effects and generate mock data to test the inference of the MG parameters. By adopting a Bayesian analysis, we explore the parameter space with the MG parameters included and find that the MG parameters have different degeneracies with the parameters of dark energy equation of state and the sum of neutrino masses. These degeneracies show how departures from GR can affect inferred cosmological parameters, motivating joint tests with future HI and cosmic microwave background observations. This work lays out the theoretical framework for analyzing the IM datasets in the search for MG effects. Detecting the MG effects with the future IM data will be crucial for understanding the nature of gravity.

\end{abstract}
\maketitle

\section{Introduction}

Our Universe is mainly dark, however, we still do not understand the nature of dark matter (DM) and dark energy (DE). 
Different DM theories have been proposed and the predicted DM masses can roughly span more than ten orders of magnitude. In such a broad mass range, there are many interesting DM candidates, such as weakly interacting massive particles~\cite{wimp}, QCD axions~\cite{qcdaxion}, warm dark matter~\cite{wdm1}, fuzzy dark matter~\cite{fdm1,fdm2,fdm3} and ultralight wave dark matter~\cite{ula1,ula2}. In this type of theories, DM is thought of as either exotic particles or fields. Recently, other exotic DM candidates are also proposed, such as the vector dark matter (dark photon) and tensor dark matter (spin-2 dark matter)~\cite{darkphoton,tensordm1,tensordm2}. 

Instead of modeling the DM with new particles and fields, we can also attribute phenomena of dark sectors to gravitational effects beyond the general relativity (GR). Therefore, another type of theories to explain DM/DE is to introduce the modified gravity (MG)~\cite{mgtheory}. 
So far, there have been a few important MG theories, such as the scalar-tensor theory~\cite{scalartensor}, effective field theory~\cite{eftde}, $f(R)$ theory~\cite{fr1,fr2} and modified Newtonian dynamics~\cite{mond}. 

The MG theories have predictions across multiple spatial scales ranging from solar system to the entire universe. These signatures have been searched for for years, however, we have not found any evidence of the deviations from GR predictions yet. The tests with the measurements from both the solar system and galaxy rotation curves actually verified that GR predictions at these scales are still valid~\cite{gmtests_solar,gmtests_rot}.

However, it is a fundamental question if the GR can precisely describe various processes at astrophysical and cosmological scales. In this regard, the dark energy survey (DES) recently measured distorted galaxy shapes and estimated the underlying dark matter distribution, from which the inferred deviations with a phenomenological parametrization of the MG models are found to be consistent with zero, confirming that the GR is still valid even on the largest scales~\cite{des}. Under the same parametrization, the MG effects are also searched for from the cosmic microwave background (CMB) and the inferred MG parameters are also consistent with zero~\cite{mg_cmb1,mg_cmb2}. With more upcoming data from optical and millimeter-wavelength surveys~\cite{lsst, csst, euclid, spt, so}, we could address this issue even better.

In addition to check the existence of possible MG effects, there is also a strong request to embed MG mechanisms in cosmological models, with the hope to solve cosmological tensions among different observational datasets, notably, the Hubble and $S_8$ tensions~\cite{hubbletension_MG,s8tension_MG}. MG theories can modify the background evolution of our Universe and perturbations of Einstein-Boltzmann equations, thereby providing intriguing mechanisms to alleviate these tensions. As an example, the recent measurements of dark energy equation of state from the DESI experiment found that dark energy may be evolving~\cite{desi2}. Nonminimally coupled scalar-field models have been investigated as possible explanations of the inferred evolving dark-energy behavior~\cite{yegen}. In light of this finding, the recent review has systematically investigated the series of MG theories involving a scalar field~\cite{scalarreview}.

The future optical surveys such as the legacy survey of space and time (LSST) and Chinese space station telescope (CSST) will have great sensitivities to measure the matter clustering at astrophysical scales so we can scrutinize any MG effects with the high-precision datasets~\cite{lsst, csst}. The recent forecasts showed that both projects can achieve percent level precision to probe the small MG effects~\cite{csst_forecast}.

Given the recent progress made in the auto-power spectrum measurements of the 21 cm signals at late Universe with $z<1.5$~\cite{meetkat, chime}, we would expect to obtain rich low-$z$ radio datasets with neutral hydrogen (HI) intensity mapping (IM) technique in the near future. Moreover, we can extend the investigations of MG theories to early Universe with the epoch of reionization (EoR) and dark ages (DA) measurements at much higher redshifts~\cite{skaMG,hongmeng}. 
In this work, we theoretically study the impact of the MG effects in the low redshift 21 cm signals and forecast the MG parameter constraints in conjunction with the high sensitivity CMB measurements in the future.

We introduce the MG effects in Sec. \ref{mgeffects} and describe the modeling of the 21 cm signals with the MG effects in Sec. \ref{statistics}. We present the results and discuss the implications in Sec. \ref{results_and_discussions} and conclude in Sec. \ref{concl}.

\section{MG effects on the matter clustering}
\label{mgeffects}

In this work, we adopt the phenomenological model with two parameters $\mu$ and $\Sigma$ which depend on the scale factor $a$ and wavenumbers $k$ to modify the gravitational constants as introduced in~\cite{firstmusigma,mgcamb}, where the analysis framework of modified growth with CAMB (\mgcamb) was established with modifications to the perturbed Einstein equations as 
\begin{equation}
    k^2 \Psi  =-4 \pi \mu G a^2 \bar{\rho}\Delta 
    \end{equation}
    for the matter fluctuations and 

\begin{equation}
    k^2(\Phi+\Psi)  =-8 \pi \Sigma G a^2 \bar{\rho} \Delta
    \end{equation}
for the Weyl potential~\cite{mgcamb}. 
Here, $G$ is the gravitational constant, $a$ is the scale factor, $\bar\rho$ is the averaged energy density and $\Delta$ denotes the energy density contrast. The variables $\Phi$ and $\Psi$ are gravitational potentials under the conformal-Newtonian gauge where the perturbed Friedmann-Robertson-Walker metric is $ds^2=a^2[-(1+2\Psi)d\tau^2+(1-2\Phi)dx^2]$ with $\tau$ and $x$ referring to the conformal time and spatial coordinates. 

From these modifications, we can find that both equations actually define two effective gravitational constants as $G_{\rm matter}=\mu G$ and $G_{\rm light}=\Sigma G$~\cite{mgcamb}. In the standard GR theory, both gravitational constants are reduced to the Newtonian one, i.e., $\mu G\rightarrow G$ and $\Sigma G\rightarrow G$ since $\mu = \Sigma = 1$ for the GR predictions.

In principle, both $\mu$ and $\Sigma$ can be any functions of $a$ and $k$, but can be derived from specific models under the quasi-static approximations (QSA) as discussed in~\cite{qsa}. Following the methodology in~\cite{mg_cmb1, des}, we adopt the simple parametrization for the functions $\mu$ and $\Sigma$ as follows
\begin{equation}
    \mu=1+\mu_0 \frac{\Omega_{\mathrm{DE}}(a)}{\Omega_{\mathrm{DE}, 0}}, \quad \Sigma=1+\Sigma_0 \frac{\Omega_{\mathrm{DE}}(a)}{\Omega_{\mathrm{DE}, 0}},
\end{equation}
where $\Omega_{\rm DE}$ is the dark energy density fraction and the subscript ``0" denotes the present values. 
In the following analysis, we will refer to the MG parameters as $\mu_0$ and $\Sigma_0$, both of which are zero for the standard GR case. 

The advantage of such a parametrization is that we can introduce the MG effects which can be directly compared to and easily interpreted by observations whereas the first-principle approaches to constructing different Lagrangian would suffer from complicated implications. 

The modified potentials can result in characteristic changes in the perturbed Einstein and Boltzmann equations. The modified perturbations of different species such as dark matter, photons, neutrinos would introduce various MG effects on observations. For example, the MG effects can leave interesting imprints on the matter clustering which can affect both the CMB lensing and spatial distribution of neutral hydrogen. Also, the modified time derivatives of the potentials can slightly change the integrated Sachs-Wolfe (ISW) effect which can affect the large-scale modes of the CMB temperature anisotropies.

\begin{figure*}[htbp]
  \includegraphics[width=15cm,height=6.5cm]{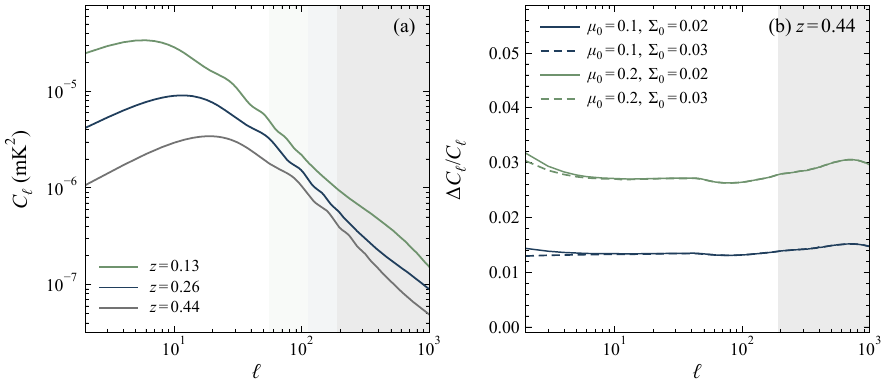}
  \caption{Modified gravity (MG) effects on 21-cm brightness temperature fluctuations. (a) The multifrequency 21-cm power spectra with MG effects are almost identical to the GR-predicted ones, indicating the MG effects are extremely weak. (b) Percent-level changes due to the MG effects. The shaded regions refer to the maximum $\ell$ ranges $\ell_{\rm max}(\nu)$ beyond which non-linear clustering is about 10\% larger than the linear clustering. We restrict the analysis to the $\ell<\ell_{\rm max}(\nu)$ ranges.}
  \label{fig:Cl_ClMG_single_z}
\end{figure*}

\begin{figure}[htbp]

  \includegraphics[width=8cm,height=6cm]{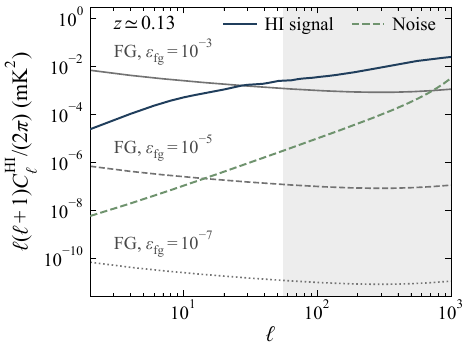}
  \caption{Angular power spectra at a representative redshift $z \approx 0.13$. The HI signal (solid blue) and instrumental noise (green dashed curve) are shown together with foreground contributions for different residual levels $\epsilon_{\rm fg}$ (gray lines with different line styles).}
  \label{fig:HI_Cl_Nl_FG}
\end{figure}

\begin{figure*}[htbp]

  \includegraphics[width=15cm,height=6.5cm]{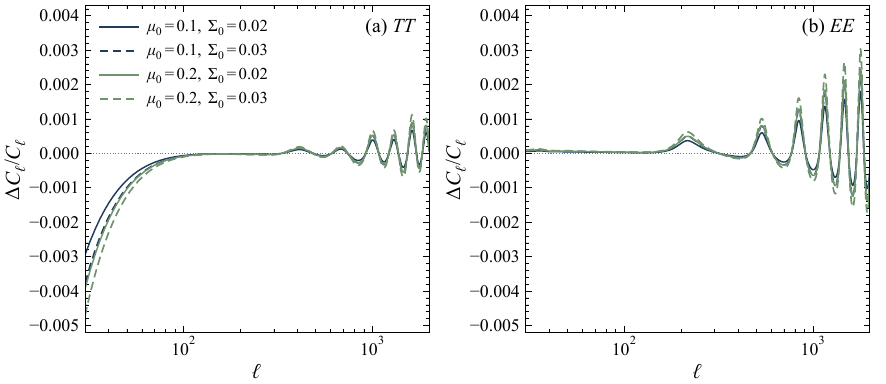}
  \caption{
    Fractional changes in the CMB $TT$ and $EE$ power spectra relative to the GR case, $\mu_0=\Sigma_0=0$. The left and right panels show the $TT$ and $EE$ spectra, respectively. 
    }
  \label{fig:delta_CMB_TT_EE_muSigma_0828}
\end{figure*}

\section{Power spectrum and likelihood functions}
\label{statistics}

\subsection{Low-$z$ HI signals}
The three dimensional matter distribution is an ideal tracer to capture these tiny deviations in both the spatial and temporal dimensions. In this work, we consider a future neutral hydrogen intensity mapping (IM) experiment with multiple frequency bands focusing on the low redshift 21 cm signals. We follow the method described in~\cite{cllimber} and calculate the 21 cm power spectrum using the Limber approximation:
\begin{equation}
\label{eq:Cl_HI}
C_\ell^{i}\simeq\int {\rm d}z\,\frac{H(z)}{c}\,\frac{\left[W_i(z)\bar{T}_{\rm HI}(z)\right]^2}{\chi^2(z)}P_m\left(k=\frac{\ell+1/2}{\chi(z)},z\right),
\end{equation}
where $c$ is the light speed, $\chi(z)$ is the comoving distance and \(P_m(k,z)\) is the matter power spectrum which encodes the MG effects. To simplify the calculations, we make a few approximations. We fix HI clustering bias $b_{\rm HI}=1$ in the mean brightness temperature which is expressed as $\bar T_{\rm HI}(z) = 188.8(1+z)^2/E(z)\Omega_{\rm HI}h\,{\rm mK}$ with a neutral hydrogen abundance of $\Omega_{\mathrm{HI}}=4.86\times10^{-4}$~\cite{cllimber}. Here, $h$ is the dimensionless Hubble constant and $E(z)=H(z)/H_0$. Also, we neglect the redshift-space distortions due to the broad bandwidths. The calculations with the Limber approximation are only accurate when the bandwidth is sufficiently broad as investigated in~\cite{qsliu}, otherwise, the exact formalism must be adopted. The non-linear corrections with \texttt{ReACT} have been included in the matter power spectrum~\cite{mgcamb}, however, we mainly focus on the linear regime of the matter clustering to avoid possible modeling errors from the non-linear effects that can introduce power-spectrum corrections $\Delta C_{\ell}(\nu)$ and impose a scale-cutoff to ensure that $\Delta C_{\ell}/C_{\ell}^{\rm linear}<0.1$ at each redshift as illustrated in Fig.~\ref{fig:Cl_ClMG_single_z} by the shaded regions.

We show three representative 21 cm power spectra in Fig. \ref{fig:Cl_ClMG_single_z}. The MG parameters can enhance or suppress matter clustering, depending on their sign and magnitude, and thereby modify the 21-cm angular power spectra. Also, the intensity mapping of neutral hydrogen can yield tomographic dark matter distribution tracing the evolution of structure growth. Therefore, the MG effects can leave unique imprints on the multifrequency 21 cm power spectra.

We consider 30 frequency bands within $980$--$1260\,{\rm MHz}$ and each band is assumed to be a top-hat window. We also assume a white noise model $N_{\ell}^{\mathrm{HI}}(\nu) = \sigma_{\mathrm{pix}}^{2}\, \Omega_{\mathrm{pix}}\, b_{\ell}^{-2}(\nu)$ at a noise level $\sigma_{\rm pix}$ and consider a Gaussian beam profile $b_{\ell}(\nu) = \exp\left[ -\ell(\ell+1)\, \theta_{\mathrm{FWHM}}^{2}(\nu)/(16\ln 2) \right]
$ with a frequency-dependent FWHM $\theta_{\mathrm{FWHM}}(\nu) = \theta_{\mathrm{ref}} \nu_{\mathrm{ref}}/\nu$.
Here, $\sigma_{\mathrm{pix}}=30\,\mu\mathrm{K}$,
$\theta_{\mathrm{ref}}=10\,\mathrm{arcmin}$, and
$\nu_{\mathrm{ref}}=1120\,\mathrm{MHz}$.
The effective pixel solid angle is fixed to
$\Omega_{\mathrm{pix}}=\pi\theta_{\mathrm{ref}}^{2}/4$ for all bands.

At radio frequencies, the Galactic foreground emission is dramatically brighter than the 21 cm signal. Different foreground removal methods have been developed and tested. In this work, we adopt a global foreground removal efficiency parameter $\epsilon_{\rm fg}$ to quantify the foreground residuals in the mock data instead of performing a map-level foreground removal as investigated in~\cite{fg21map}. 
We consider four types of radio-frequency foreground residuals including Galactic synchrotron, point sources, Galactic free-free and extra-Galactic free-free emissions. We model each component with a power-law power spectrum following the method in~\cite{santos2005} and generate the mock data for the summed foreground residuals as
\begin{equation}
\label{eq:Cl_fg}
C_{\ell}^{\mathrm{fg}}=\sum_{m=1}^{4}\epsilon_{\mathrm{fg}}^2 A_m\left(\frac{\ell_{\mathrm{ref}}}{\ell}\right)^{\beta_m}\left(\frac{\nu_{\mathrm{fg,ref}}}{\nu_c}\right)^{2\alpha_m}.
\end{equation}
Here, $\nu_c$ is the central frequency of each bin. We take
\(\ell_{\mathrm{ref}}=1000\), \(\nu_{\mathrm{fg,ref}}=130\,{\rm MHz}\), and
\(\epsilon_{\mathrm{fg}}=10^{-7}\). The parameter \(\epsilon_{\mathrm{fg}}\) describes the residual foreground level after foreground cleaning. We use the same foreground parameters as listed in~\cite{santos2005}. We show the power spectra of noise and foreground residuals with three efficiencies in Fig. \ref{fig:HI_Cl_Nl_FG}.

We can construct the mock data for the 21 cm signals as $ {\hat C}_{\ell}^i=C_{\ell}^i(\boldsymbol{\theta}^{\ast})$ where $\boldsymbol{\theta^{\ast}}$ denotes the fiducial parameters, and explore the parameter inference with the likelihood function
\begin{equation}
\chi^2_{\rm HI}(\boldsymbol{\theta})=-2\ln\mathcal{L}
=\sum_i\sum_\ell\left[\frac{{\hat C}_{\ell}^i-C_\ell^i(\boldsymbol{\theta})}{\Delta C_\ell^i}\right]^2 .
\end{equation} where the summation is done for all the frequency bands and multipoles within $2 \leq \ell \leq \ell_{\rm max}(\nu_i)$. The power spectra are not binned so $\Delta \ell_{\rm HI}=1$ and the power-spectrum covariance matrix is approximately diagonal since we assume a broad bandwidth. Therefore, the diagonal elements, i.e., the power spectrum errors, can be theoretically expressed as $\Delta C_\ell^i
=\sqrt{{2}/
{[(2\ell+1)f_{\rm sky}^{\rm HI}\Delta\ell_{\rm HI}]}
}\left(C_{\ell}^i(\boldsymbol{\theta}^{\ast})+N^{{\rm HI},i}_{\ell}+C_{\ell}^{{\rm fg}, i}\right)$ where the variance due to the instrumental noise and foreground residuals is also included.

\subsection{Cosmic Microwave Background}
In this work, we adopt CMB as a prior on the standard cosmological parameters and mainly focus on the MG parameters $\mu_0, \Sigma_0$. We calculate the CMB primary and lensing power spectra using \mgcamb. 
Modified gravity changes the evolution of the gravitational potentials and can alter both the late-time integrated Sachs--Wolfe (ISW) contribution and CMB lensing. The sign and amplitude of these effects depend on the MG parameters. As seen from Fig. \ref{fig:delta_CMB_TT_EE_muSigma_0828}, there is a power deficit at small multipole of the CMB temperature power spectrum. Changes in lensing modify the smoothing of the acoustic peaks and troughs in temperature and polarization.
The CMB lensing can measure the projected dark matter distribution along the line of sight and it is sensitive to the Weyl potential $(\Psi+\Phi)/2$. However, it does not contain the redshift information so it has less constraining power on the structure growth, which is complemented by the tomographic 21 cm measurements, although the 21 cm signal is a biased tracer of dark matter distribution.

We generate mock data for the \(TT\), \(TE\), and \(EE\) power spectra in the multipole range $30 \leq \ell \leq 1996 $. We also include the CMB lensing power spectrum $C_\ell^{\phi\phi}$ at $2 \leq \ell \leq 1000$. We have tested that the nonlinear effects of lensing power spectrum are less than 20\% and have negligible impact on the MG constraints. The CMB likelihood function is 

\begin{equation}
\chi^2_{\rm CMB,primary}(\boldsymbol{\theta})=\sum_\ell
\Delta\mathbf{C}_\ell^T(\boldsymbol{\theta}){\rm Cov}_\ell^{-1}
\Delta\mathbf{C}_\ell(\boldsymbol{\theta}).\label{cmblike}
\end{equation}
Here, $\Delta\mathbf{C}$ refers to a vector of power-spectrum differences between the theoretical predictions $C_{\ell}(\boldsymbol{\theta})$ and the mock spectra ${\hat C}_{\ell}=C_{\ell}(\boldsymbol{\theta^{\ast}})$, and is expressed as $\Delta\mathbf{C}_\ell(\boldsymbol{\theta})=
[{\hat C}_{\ell}^{TT}-C_\ell^{TT}(\boldsymbol{\theta}), 
{\hat C}_{\ell}^{EE}-C_\ell^{EE}(\boldsymbol{\theta}),
{\hat C}_{\ell}^{TE}-C_\ell^{TE}(\boldsymbol{\theta})]^T$.
The full covariance of the mock power spectra is 
\begin{equation}\label{eq:cov}
\setlength{\arraycolsep}{3pt}
\begin{aligned}
&{\rm Cov}_\ell=\frac{2}{(2\ell+1)f_{\rm sky}\Delta \ell}\\[1pt]
&{}\times\begin{pmatrix}
(\hat C_\ell^{TT,n})^2 & (\hat C_\ell^{TE})^2 & \hat C_\ell^{TT,n}\hat C_\ell^{TE}\\[2pt]
(\hat C_\ell^{TE})^2 & (\hat C_\ell^{EE,n})^2 & \hat C_\ell^{EE,n}\hat C_\ell^{TE}\\[2pt]
\hat C_\ell^{TT,n}\hat C_\ell^{TE} & \hat C_\ell^{EE,n}\hat C_\ell^{TE} &
\begin{gathered}
\tfrac12\bigl[\hat C_\ell^{TT,n}\hat C_\ell^{EE,n}\\[-2pt]
{}+(\hat C_\ell^{TE})^2\bigr]
\end{gathered}
\end{pmatrix},
\end{aligned}
\end{equation}
which is the covariance matrix used in Eq. (\ref{cmblike})~\cite{cov2006,zhangyue_cov}, where $\Delta \ell=1$, $\hat C_\ell^{TT,n}=\hat C_\ell^{TT}+N_\ell^{TT}$ and $\hat C_\ell^{EE,n}=\hat C_\ell^{EE}+N_\ell^{EE}$.
Also we consider instrumental noise and FWHM as listed in Table \ref{tab:survey_baseline}. We compute the lensing reconstruction noise with \texttt{plancklens}\cite{pklens}. Given the fact that CMB lensing has negligible correlations with the primary CMB, we add CMB lensing likelihood independently as \begin{equation}
\chi^2_{\phi\phi}(\boldsymbol{\theta})=\sum_\ell
\left[
\frac{{\hat C}_{\ell}^{\phi\phi}-C_\ell^{\phi\phi}(\boldsymbol{\theta})}{\Delta C_\ell^{\phi\phi}
}\right]^2,
\end{equation}
where the lensing error is expressed with the Knox formula as $\Delta C_{\ell}^{\phi\phi}=\sqrt{2/[(2\ell+1)\Delta \ell f_{\rm sky}]}(C_{\ell}^{\phi\phi}+N_{\ell}^{\phi\phi})$ where $\Delta \ell=1$ and we adopt the lensing reconstruction noise for the minimum-variance quadratic estimator~\cite{mvqe}. The likelihood function of CMB is thus
$\chi^2_{\rm CMB,tot}(\boldsymbol{\theta})=\chi^2_{\rm CMB,primary}(\boldsymbol{\theta})
+\chi^2_{\phi\phi}(\boldsymbol{\theta})$.

\begin{table}[ht]
\centering
\caption{Baseline survey and instrumental parameters for the mock HI
and CMB temperature and polarization data. The HI beam is specified
at the reference frequency $\nu_{\mathrm{ref}}$.}
\label{tab:survey_baseline}
\begin{tabular}{lcc}
\hline\hline
Parameter & HI & CMB \\
\hline
$f_{\mathrm{sky}}$
& $1.0$
& $1.0$ \\
$\theta_{\mathrm{FWHM}}$
& $10\,\mathrm{arcmin}$
& $1\,\mathrm{arcmin}$ \\
$\nu_{\mathrm{ref}}$
& $1120\,\mathrm{MHz}$
& -- \\
$\sigma_{\mathrm{pix}}$
& $30\,\mu\mathrm{K}$
& -- \\
$\Delta\nu$
& $9.33\,\mathrm{MHz}$
& -- \\
$\Delta_T$
& --
& $1\,\mu\mathrm{K}\,\mathrm{arcmin}$ \\
$\Delta_P$
& --
& $\sqrt{2}\,\mu\mathrm{K}\,\mathrm{arcmin}$ \\
\hline\hline
\end{tabular}
\end{table}

\section{Results and discussions}
\label{results_and_discussions}
We generate synthetic HI power spectra at 30 frequency bands, the primary CMB anisotropy and lensing power spectra with the instrumental parameters listed in Table \ref{tab:survey_baseline}. We adopt the Bayesian analysis and infer the cosmological parameters by running the Markov chain Monte Carlo (MCMC) simulations.

\begin{figure*}
\includegraphics[width=8cm,height=8cm]{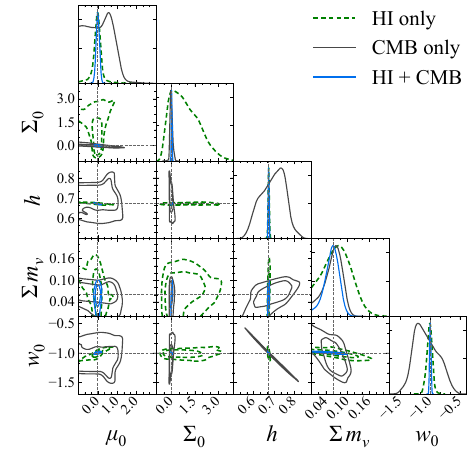}%
\hspace{0.5cm}%
\includegraphics[width=8cm,height=8cm]{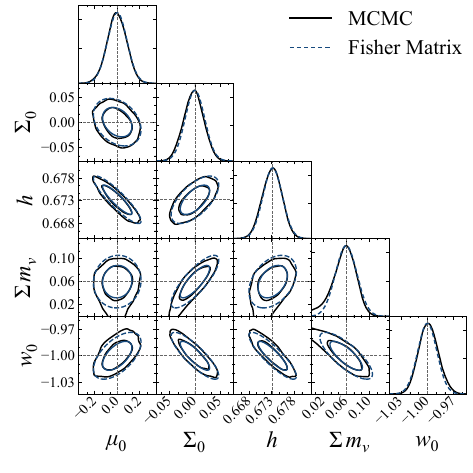}
\caption{Marginalized posterior constraints on $\mu_0$, $\Sigma_0$, $h$, $m_\nu$, and $w_0$ from the HI-only, CMB-only, and joint HI+CMB MCMC analyses.}
\label{fig:triangle_MCMC_CMB_HI_HICMB}
\end{figure*}

In the left panel of Figure~\ref{fig:triangle_MCMC_CMB_HI_HICMB}, we show the posterior distributions of cosmological parameters using the HI-only, CMB-only and joint datasets. The two different datasets have distinct constraining power since the degeneracy directions of the posterior contours are quite different among these parameter pairs, such as the MG parameters $\mu_0, \Sigma_0$.
The CMB can constrain the parameter $\Sigma_0$ well whereas the HI can only set stringent limit on the parameter $\mu_0$. The reason is that MG changes the ISW effect of the primary CMB, also introduces an amplified lensing modulations. Both changes are sensitive to the Weyl potential $(\Psi+\Phi)/2$ that is directly modified by the parameter $\Sigma_0$. The HI spatial fluctuations mainly contain enhanced clustering information at linear scales but can trace the structure growth at different epochs corresponding to different observing frequencies. Thus, we can constrain the parameter $\mu_0$ very well.

As seen from the one dimensional likelihood functions in the left plot, the HI can set tight constraints on the Hubble constant $h$. But there are still significant correlations between the Hubble constant and the MG parameters even when joint estimation is performed. These degeneracies indicate that nonzero MG parameters can introduce offsets to the Hubble constant.
As seen from the bottom row for the correlations between the constant equation of state (EoS) $w_0$ and other parameters, neither the HI nor the CMB can tightly constrain $w_0$. However, the error of $w_0$ is dramatically reduced once both datasets are combined. This implies that the joint dataset is a promising probe for dark energy since it can affect both the early and late Universe physics.

In the right panel, we also compare the constraints of the joint dataset using both the MCMC and Fisher Matrix calculations. We find that both results are consistent with the fiducial values and the Fisher Matrix estimation is also consistent with the MCMC analysis. This agreement provides an internal consistency check between the two forecast methods under the adopted signal and likelihood assumptions.

\begin{figure}

\includegraphics[width=8cm,height=8cm]{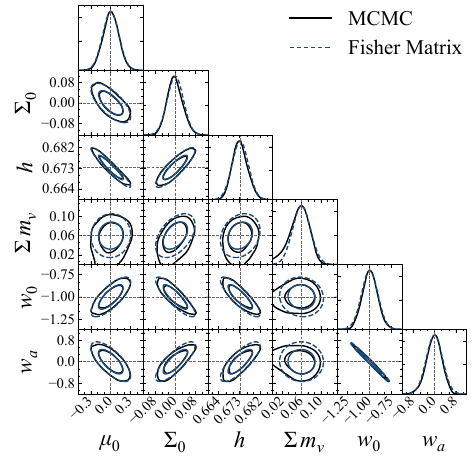}
\caption{Comparison of MCMC and Fisher forecasts for the CPL model with $\mu,\Sigma$ modified-gravity parametrization using joint CMB+HI mock data.}
\label{fig:triangle_MCMC_Fisher_6params}
\end{figure}

The recent DESI data revealed that the dark energy may be dynamically evolving~\cite{desi2}. In light of this, we introduce one parameter $w_a$ to quantify the first-order time derivative of the EoS and study how the HI measurements can constrain this parameter. This parametrization is also known as the CPL model $w(a)=w_0+w_a(1-a)$~\cite{cpl1,cpl2}.

We infer the parameters using the mock HI datasets while imposing a prior on the cosmological parameter with the CMB mock data. We show the contours in Fig. \ref{fig:triangle_MCMC_Fisher_6params} for the extended model. 
This new parameter does not change the similar parameter correlations for the parameter set adopted in Fig. \ref{fig:triangle_MCMC_CMB_HI_HICMB}, but can slightly enlarge the parameter errors.
The contours show additional degeneracies between the dark energy and MG parameters, indicating that the MG effects may partially contribute to the dynamical dark energy (DDE). As discussed in~\cite{yegen}, a nonminimal coupling between the gravity and a scalar field is required to reproduce the $w_0\mbox{-}w_a$ contours by DESI. We may investigate how the predictions of such nonminimally coupled models relate to the $\mu_0, \Sigma_0$ phenomenological parameterization. However, establishing this correspondence is beyond the scope of this work and we defer it to the future studies.

\begin{figure}[htbp]

\includegraphics[width=8cm,height=8cm]{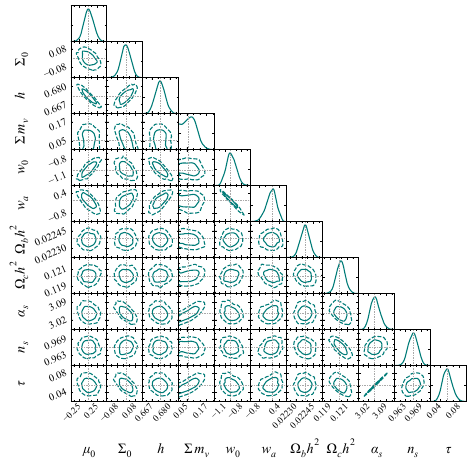}
\caption{Posterior distributions of the cosmological, modified-gravity, neutrino-mass, and CPL dark-energy parameters constrained by the HI+CMB data. We define $\alpha_s \equiv \ln(10^{10}A_s)$.}
\label{fig:triangle_MCMC_11params_HIcmb_muSigma}
\end{figure}

To check the full impact of standard cosmological parameters, we vary five additional parameters in the standard model. We find that all the inferred parameters for this extended model are consistent with the fiducial values shown as horizontal and vertical dashed lines (Fig.\ref{fig:triangle_MCMC_11params_HIcmb_muSigma}). The parameter priors are $-1<\mu_0<3$, $-1<\Sigma_0<4$, $0.5<h<0.9$, $0.02<\Omega_bh^2<0.025$, $0.09<\Omega_ch^2<0.16$, $2.6<\alpha_s<3.5$, $0.88<n_s<1.06$, $0.01<\tau<0.12$, $0<\sum m_{\nu}<0.6$ eV, $-3<w_0<1$ and $-5<w_a<5$.
We also find that the correlation between the neutrino mass and the optical depth still exists even if they are now inferred from MG models. To set stringent limits on the neutrino mass, this implies that we need to well constrain the optical depth, which is also degenerate with the MG parameters.

\begin{table}[t]
\centering
\caption{Marginalized constraints on cosmological parameters from CMB-only, HI-only, and joint HI+CMB analyses. The results correspond to the posterior distributions shown in Fig.~\ref{fig:triangle_MCMC_CMB_HI_HICMB}. Results are given as posterior means with 68\% credible intervals.}
\label{tab:main_constraints_wcdm}
\begin{tabular}{c|ccc}
\hline
Parameter & HI & CMB & HI + CMB \\
\hline
$\mu_0$
& $-0.031^{+0.191}_{-0.167}$
& $<0.481$
& $-0.003^{+0.086}_{-0.085}$ \\
$\Sigma_0$
& $0.85^{+0.59}_{-1.18}$
& $-0.025^{+0.054}_{-0.095}$
& $-0.002\pm0.020$ \\
$h$
& $0.6737\pm0.0027$
& $0.694^{+0.071}_{-0.050}$
& $0.6731^{+0.0021}_{-0.0022}$ \\
$m_\nu$
& $0.072^{+0.038}_{-0.041}$
& $0.060^{+0.030}_{-0.018}$
& $0.056^{+0.023}_{-0.016}$ \\
$w_0$
& $-1.011^{+0.048}_{-0.042}$
& $-1.07^{+0.16}_{-0.25}$
& $-0.998^{+0.011}_{-0.012}$ \\
\hline
\end{tabular}
\end{table}

\begin{figure}[htbp]

\includegraphics[width=8cm,height=5cm]{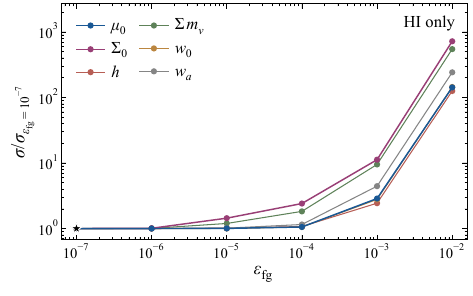}
\caption{Relative Fisher forecast uncertainties from HI-only data as a function of the residual foreground amplitude $\epsilon_{\rm fg}$.}
\label{fig:HI_uncertainty_vs_epsilon}
\end{figure}

In the previous calculations, we assume the foreground residual is negligible with a foreground removal efficiency at $\epsilon_{\rm fg}=10^{-7}$. For no foreground removal, the corresponding efficiency parameter $\epsilon_{\rm fg}=1$. Next we study the impact of different residual levels on the constraints of the parameters, especially the MG parameters. 
For the foreground-residual test, we fix the HI thermal noise with the parameters listed in Table~\ref{tab:survey_baseline}.
In Fig. \ref{fig:HI_uncertainty_vs_epsilon}, we adopt the Fisher Matrix formalism to estimate the parameter errors, which decrease as the foreground removal efficiency $\epsilon_{\rm fg}$ improves (with the values decreasing). Within this simplified residual-power model, the forecast errors are only weakly degraded for $\epsilon_{\rm fg}\lesssim10^{-5}$. This threshold does not by itself demonstrate the performance of map-level foreground cleaning or quantify possible signal loss.

\begin{figure}[htbp]

\includegraphics[width=8cm,height=5cm]{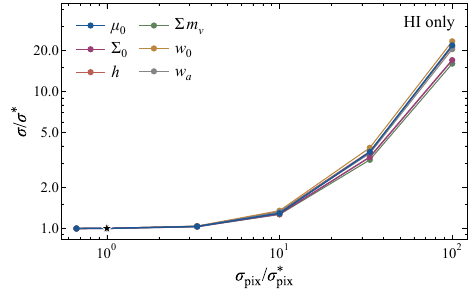}
\caption{Relative Fisher forecast uncertainties from HI-only data as a function of the pixel-noise amplitude $\sigma_{\rm pix}$.}
\label{fig:HI_uncertainty_vs_sigmapix}
\end{figure}

We also study the impact of instrumental noise on the inferred MG parameters in Fig. \ref{fig:HI_uncertainty_vs_sigmapix}. We choose a reference noise level at $\sigma^{\ast}_{\rm pix}=30\,{\mu\rm K}$ and vary the noise levels $\sigma_{\mathrm{pix}}$ by a factor of $\sigma_{\rm pix}/\sigma^{\ast}_{\rm pix}$ while fixing the foreground residual parameter $\epsilon_{\mathrm{fg}}=10^{-7}$. The gain of the noise reduction is around a factor of five as the noise level drops from 50 $\mu\rm K$ to 1 $\mu \rm K$.

\begin{figure}[htbp]

\includegraphics[width=8cm,height=8cm]{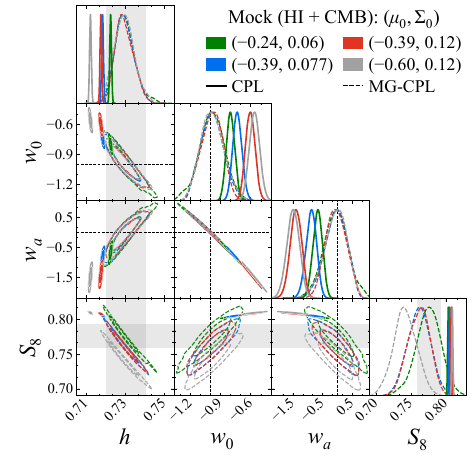}
\caption{We generate mock HI and CMB data with the modified-gravity signals
specified by the $(\mu_0,\Sigma_0)$ values in the legend.
We analyze the same mock data assuming either a CPL model with
$\mu_0=\Sigma_0=0$ (solid contours) or an MG-CPL model with
$\mu_0$ and $\Sigma_0$ free (dashed contours).}
\label{fig:bias_triangle_hw0wa_sigma8_CPL}
\end{figure}

\begin{figure}

\includegraphics[width=8cm,height=8cm]{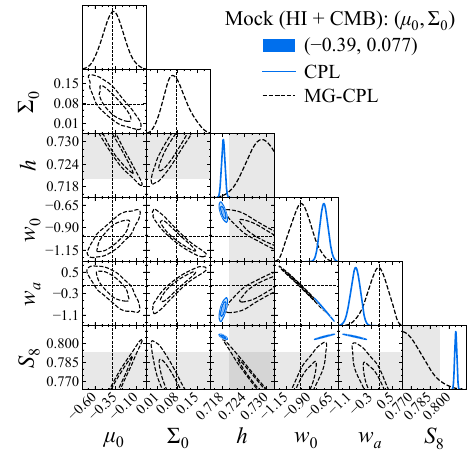}
\caption{We generate mock HI and CMB data with a modified-gravity signal
specified by $\mu_0=-0.39$ and $\Sigma_0=0.077$.
We analyze the same mock data assuming either a CPL model with
$\mu_0=\Sigma_0=0$ (solid blue contours) or an MG-CPL model with
$\mu_0$ and $\Sigma_0$ free (dashed black contours).}
\label{fig:bias_triangle_hw0wa_sigma8_CPL2}
\end{figure}

Different from the mock data analyzed in Figs. \ref{fig:triangle_MCMC_CMB_HI_HICMB}, \ref{fig:triangle_MCMC_Fisher_6params} and \ref{fig:triangle_MCMC_11params_HIcmb_muSigma} where $\mu_0=0, \Sigma_0=0$. Next, we generate the mock data with nonzero MG parameters as shown in the legend of Fig. \ref{fig:bias_triangle_hw0wa_sigma8_CPL}. For the parameter inference, we compare the posterior distributions inferred from the GR-based CPL and MG models for the parameter set $(h, S_8, w_0, w_a)$, corresponding to the solid and dashed lines in Fig. \ref{fig:bias_triangle_hw0wa_sigma8_CPL}, where we only show the same parameter set shared by two models. 
As verified earlier, the inferred parameters are unbiased when the MG parameters $\mu_0, \Sigma_0$ are also varied. However, fixing these two parameters at zero can introduce biases to other cosmological parameters.
For the $h$--$S_8$ contours, fitting MG-generated mock data with GR can shift the inferred parameters relative to their input values. This illustrates the possible bias from assuming an incorrect gravitational model, but does not establish an alleviation of the observed $H_0$ or $S_8$ tensions. 
Allowing the MG parameters to vary also has a statistical cost, since the errors of the four parameters are significantly increased by introducing the two extra degrees of freedom. In Fig. \ref{fig:bias_triangle_hw0wa_sigma8_CPL2}, we show the full parameter sets of both models with dashed and solid lines, respectively for a specific MG scenario.

\section{Conclusions}
\label{concl}

The MG theories have been scrutinized across multiple spatial scales but GR predictions are still found to be consistent with those measurements. However, to further test these MG theories, we need to study the gravitational effects on the largest scales that can only be accessed by astrophysical and cosmological observations, which can cover a unique spatial and temporal window to search for the exotic MG signatures.
The low redshift intensity mapping of neutral hydrogen can yield faster sky-surveying speeds and gain sufficiently high sensitivities to precisely map the matter fluctuations at linear scales, thereby making it an ideal probe for MG effects at cosmological scales.

In this work, we adopted a phenomenological MG model with two parameters directly modifying the gravitational constants experienced by both the matter and light, and theoretically calculated multifrequency 21-cm power spectra with the MG effects included. We generated the synthetic mock power spectra for 21-cm by combining the predicted signals with the instrumental noise and foreground residuals.
In order to determine the full constraining power of the late-universe 21-cm signals, we also adopted the CMB as a prior to fix the MG effects in the early Universe.

We adopted the Bayesian analysis to derive the parameter posterior distributions.
We tested parameter constraints from both the HI and CMB datasets with three types of models, which are 1) the minimal model with MG parameters, Hubble constant, neutrino mass and a constant dark energy equation of state; 2) the same model as 1) but with an extra parameter corresponding the time-derivative of the equation of state; 3) the extended model with all the parameters included in model 2) and five other cosmological parameters. From these tests, we studied different degeneracies among the parameters of MG theories, dark energy and neutrino masses and found that nonzero MG parameters could have nonnegligible impact on the parameters $h, \sum m_{\nu}, w_0$.

In light of these interesting degeneracies, we investigated the possibility of addressing both the Hubble and $S_8$ tensions with the MG theories. Specifically, we generated mock data sets with nonzero MG effects and inferred the Hubble constant and $S_8$ parameter with the standard model and MG models, respectively. The mock-data results illustrate that unmodeled MG effects can bias inferred values of $H_0$ and $S_8$. In principle such effects might be relevant to one tension, both tensions, or neither; whether they alleviate the observed discrepancies must be established using real data.

In addition, we varied the experimental settings by changing both levels of the foreground residual and the instrumental noise. With a Fisher Matrix formalism, we forecasted the parameter errors with respect to these experimental parameters. Within our simplified residual-foreground model, values $\epsilon_{\rm fg}\lesssim10^{-5}$ yield comparatively small degradation of the forecast constraints.

With more 21 cm data taken in the coming years, it would be important to probe delicate departures from GR predictions on cosmological scales.
From the future HI IM experiments imaging the low redshift Universe, we can obtain robust radio measurements of the matter fluctuations on cosmological scales, thereby setting more stringent limits on the MG theories. Either finding out some departures or achieving confirmation from GR predictions would be important for understanding the nature of gravity.

\section*{Acknowledgment}
This work is supported by the starting grant of USTC. This study used the package \mgcamb\, and \texttt{ReACT}. 

\bibliographystyle{unsrt}
\bibliography{mgref}
\end{document}